\documentclass[preprint,12pt, a4paper]{elsarticle}

\usepackage{amssymb}
\usepackage{hyperref}
\usepackage{lineno}

\usepackage[T1]{fontenc}
\usepackage[utf8]{inputenc}
\usepackage{lmodern,microtype}
\usepackage{graphicx,booktabs,tabularx,array,xcolor,listings,float}
\newcommand{\code}[1]{\texttt{\small #1}}
\newcolumntype{L}{>{\raggedright\arraybackslash}X}
\newcolumntype{P}[1]{>{\raggedright\arraybackslash}p{#1}}
\journal{SoftwareX}

\begin{document}
\renewcommand{\labelenumii}{\arabic{enumi}.\arabic{enumii}}

\begin{frontmatter}



\title{FrugalEDA-installer: one tag, seven platforms for traceable scientific software suites}

\author[a,b]{Pascal Febvre\corref{cor1}}
\author[b]{Arsenii Serebriakov}
\author[c]{Eric K. Herman}
\cortext[cor1]{Corresponding author. E-mail: pascal.febvre@univ-smb.fr}
\address[a]{Université Savoie Mont Blanc, 73376 Le Bourget-du-Lac, France}
\address[b]{SEFIRA, 229 rue St Honoré, 75001 Paris, France}
\address[c]{Commons Caretakers BV, Science Park 400, 1098 XH Amsterdam, The Netherlands}

\begin{abstract}
Electronic circuit design on the desktop often relies on several applications, such as schematic and layout editors, simulators, scientific libraries, and data processing and plotting tools. These are often developed separately, which makes it hard for them to work together as an integrated software suite. FrugalEDA-installer is an open-source continuous integration and delivery (CI/CD) pipeline that assembles the published releases of such components into one offline installer per platform. Users download a single file and obtain a configured suite. Each installer is released with a bill of materials giving the version and checksum of every downloaded component. We demonstrate the pipeline on FrugalEDA, a suite for superconducting circuit design: one git tag produced installers for seven macOS, Windows and Linux platforms in 19 minutes. The scripts are a documented starting point for other multi-application suites.
\end{abstract}


\end{frontmatter}

%\linenumbers

\section*{Required Metadata}

\section*{Current code version}

\begin{table}[H]
\small
\begin{tabular}{|l|>{\raggedright\arraybackslash}p{5.3cm}|>{\raggedright\arraybackslash}p{6.4cm}|}
\hline
\textbf{Nr.} & \textbf{Code metadata description} & \textbf{Metadata} \\
\hline
C1 & Current code version & v1.0.0 \\
\hline
C2 & Permanent GitHub link to code/repository used for this code version & \href{https://github.com/frugaleda/frugaleda-installer/tree/v1.0.0-release}{\texttt{https://github.com/frugaleda/}\newline \texttt{frugaleda-installer/tree/}\newline \texttt{v1.0.0-release}} \\
\hline
C3 & Legal Code License   & Apache License 2.0 \\
\hline
C4 & Code versioning system used & git \\
\hline
C5 & Software code languages, tools, and services used & Bash, PowerShell, YAML, JavaScript (Qt Installer Framework scripts), GitLab CI/CD and package registry, makeself \\
\hline
C6 & Compilation requirements, operating environments \& dependencies & Bash, curl, tar, unzip; Qt Installer Framework (macOS, Windows, Linux x64) or makeself 2.7.1 (Linux arm64, fetched automatically) \\
\hline
C7 & If available Link to developer documentation/manual & \url{https://frugaleda.gitlab.io}; README.md of the repository \\
\hline
C8 & Support email for questions & \href{mailto:frugaleda@sfq.fr}{frugaleda@sfq.fr} \\
\hline
\end{tabular}
\caption{Code metadata}
\label{tab:code} 
\end{table}

\section{Motivation and significance}
\label{sec:motivation}

Electronic circuit design relies not on one program but on a chain of them: schematic and layout editors, simulators, scientific libraries, and tools to process and plot data. Open-source flows for chip design, for example, are built from several distinct tools, for digital~\cite{openroad,openlane,realsilicon} as well as analog circuits~\cite{fath2024,ihppdk}. Such programs often come from different groups, use different languages and build systems, and evolve at their own pace. Integration is therefore a barrier: users must find, install and connect every tool before obtaining a first result. This makes it harder to follow established recommendations for scientific computing~\cite{bestpractices} and for robust, sustainable research software~\cite{robust,fourrec} as well as the FAIR principles (findable, accessible, interoperable and reusable) for research software~\cite{fair4rs}. Closely related fields face the same difficulty: similar needs for workflow integration and interoperability are reported, for example, in the development of quantum algorithms~\cite{quirke}.

\begin{figure}[!t]
\centering
\includegraphics[width=\textwidth]{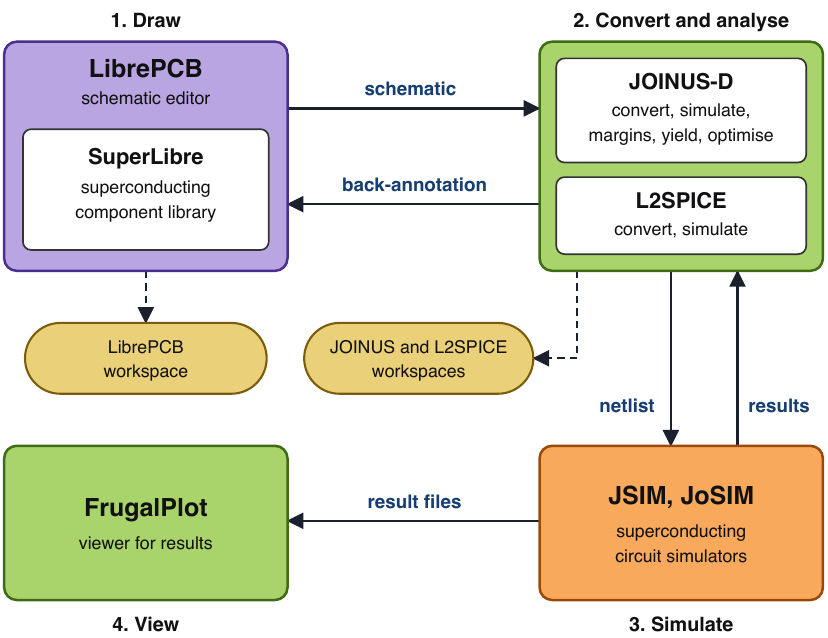}
\caption{The FrugalEDA design flow, used here as the demonstration case. Green: FrugalEDA applications (JOINUS-D, L2SPICE, FrugalPlot); violet: third-party schematic editor (LibrePCB); orange: circuit simulators (JSIM, JoSIM); ochre, rounded: workspace folders, which hold the user's files and are kept when the suite is uninstalled. Solid arrows show the data exchanged and dashed arrows the files saved. For margin, yield and optimisation analyses, JOINUS-D repeats the simulation step on many variants of the circuit. Claude (Anthropic) assisted with the drawing.}
\label{fig:flow}
\end{figure}

The FrugalEDA suite is a typical case. It supports the design of superconducting digital circuits, a field where the lack of suitable design automation tools has long been identified as an obstacle~\cite{fourie2018,joinus,coldflux}. Designers have long combined tools of different origins~\cite{gajtools}: circuit simulators such as JSIM~\cite{jsim}, JoSIM~\cite{josim}, WRspice (the successor of JSPICE3~\cite{wrspice}) and PSCAN~\cite{pscan}, Lmeter~\cite{lmeter} for inductance extraction, KLayout~\cite{klayout} for layout, and commercial software such as Cadence~\cite{cadence} for schematics, layout, verification and logic simulation, after adaptation to superconducting circuits~\cite{gajmethod}, or Sonnet~\cite{sonnet} for electromagnetic simulation. Cadence is used by academic teams, but its cost was already reported in 1999 as a deterrent for small companies~\cite{gajtools}. Such costs can limit the transfer of technology from academic teams to industry. The 1999 survey also found only a few coherent and integrated design environments, and a 2018 review still described the available tools as fragmented and incomplete for the design of very large circuits~\cite{fourie2018}. FrugalEDA originates from JOINUS, a research tool started in 2017 within the ColdFlux/SuperTools project~\cite{coldflux} to simplify the design and analysis of superconducting circuits~\cite{joinus}, and extends this work to a complete flow from schematic to verified circuit (Fig.~\ref{fig:flow}).

Schematics are drawn with LibrePCB~\cite{librepcb}, an independent open-source tool for the design of printed circuit boards. FrugalEDA uses its schematic editor together with SuperLibre, a dedicated library of superconducting components; its layout editor is not yet part of the flow. Two applications then convert the schematics into netlists and run the simulations: L2SPICE, focused on conversion and simulation, and JOINUS-D, the successor of JOINUS, which adds margin, yield and optimisation analyses. Both rely on two circuit simulators, JSIM~\cite{jsim} and JoSIM~\cite{josim}. Results are displayed with FrugalPlot, based on QCustomPlot~\cite{qcustomplot}. SuperLibre, L2SPICE, FrugalPlot and the extension of JOINUS into JOINUS-D are developed within the FrugalEDA project, whereas LibrePCB, JSIM and JoSIM are external projects.

These components are written mostly in C and C++, partly with the Qt framework, and live in separate repositories. Users work on macOS, Windows and Linux, on Intel and ARM processors, and move between programs that must find each other on the computer.

Before version 1.0.0, FrugalEDA installers were assembled by hand on developers' machines. This approach does not scale: six platform-specific components on seven platforms give 42 combinations to collect, check and package for each release, in addition to the platform-independent library and examples.

Existing solutions address related needs (Table~\ref{tab:related}). Large software stacks, mainly on high-performance computing systems, are managed with Spack~\cite{spack}, EasyBuild~\cite{easybuild} or the European Environment for Scientific Software Installations (EESSI)~\cite{eessi}. Conda-based channels such as Bioconda~\cite{bioconda} serve users who are at ease with a package manager. Containers~\cite{docker} and container-based desktops such as Neurodesk~\cite{neurodesk} isolate a complete environment, at the cost of an additional layer between the user and the desktop. Snap distributes application packages for Linux only~\cite{sideloader}. In a scientific field, a related effort is MateriApps~\cite{materiapps}, which offers a virtual environment and a set of installation scripts for materials science simulations. Within this journal, a recent framework for continuous integration and delivery (CI/CD) automates the deployment of container images on isolated servers~\cite{dockerdeploy}; FrugalEDA-installer applies similar automation to desktop applications installed by their users. Conda constructor~\cite{constructor} comes closest in form: it bundles a set of conda packages into a single installer for macOS, Windows or Linux, but its components must first exist as conda packages. FrugalEDA-installer instead starts from the native releases that each project publishes, whatever their language or build system. Users get what they expect from a graphical suite: one file to download, a familiar installation procedure and native applications, with no compiler, package manager or network access.

\begin{table}[!t]
\caption{Position of FrugalEDA-installer with respect to related approaches. The table describes the usual use of each approach, not its limits.}
\label{tab:related}
\footnotesize
\begin{tabularx}{\textwidth}{@{}P{3.1cm} L L@{}}
\toprule
Approach & Main target & What the user needs \\
\midrule
Spack, EasyBuild, EESSI & Large stacks on clusters and workstations & Command line; build tools or a mounted software repository \\
Conda, Bioconda & Packages and environments & A package manager and network access \\
Conda constructor & Sets of conda packages & One downloaded file, built from conda packages only \\
Containers, Neurodesk & Complete isolated environments & A container engine or a hosted service \\
Snap & Individual Linux applications & A Linux system with the Snap service \\
MateriApps & Materials science simulation codes & A virtual machine, or shell scripts that install each code \\
\textbf{FrugalEDA-installer} & \textbf{A suite of native desktop applications and simulators} & \textbf{One downloaded file} \\
\bottomrule
\end{tabularx}
\end{table}

FrugalEDA-installer provides an open and tested method to distribute a complete suite of scientific applications on seven platforms, using standard tools. It combines: (i)~one manifest that pins the whole suite; (ii)~a naming and layout contract that decouples the components from the installer; (iii)~two types of installer built from the same files and descriptions: a graphical one, based on the Qt Installer Framework~\cite{qtifw}, and a terminal one, based on makeself~\cite{makeself}, for Linux arm64, where the first is not available; and (iv)~a bill of materials published with each installer, i.e.\ the list of all the applications, simulators and libraries it contains, with their version numbers. This list makes it possible to trace the tools used to obtain a given result.

\section{Software description}
\label{sec:description}

FrugalEDA-installer is developed on GitLab\footnote{\url{https://gitlab.com/frugaleda/frugaleda-installer}}, whose CI/CD service and package registries it uses; the source code and the released installers are mirrored on GitHub (Tables~\ref{tab:code} and~\ref{tab:exe}). It consists of about 3600 lines of scripts and pipeline configuration, comments included, together with the metadata and installation scripts of each component.

\subsection{Software architecture}
\label{sec:architecture}

\begin{figure}[!t]
\centering
\includegraphics[width=\textwidth]{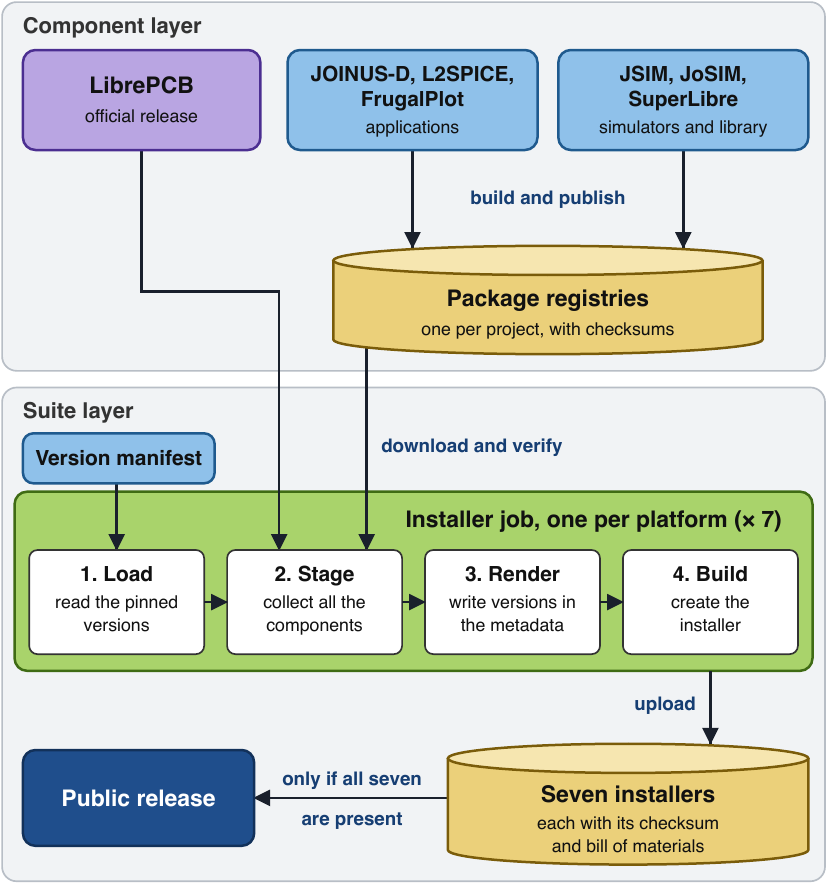}
\caption{Build and distribution chain of FrugalEDA-installer. Blue: component repositories and version manifest; violet: third-party release; ochre cylinders: package registries; green: installer job, run once per platform; dark blue: public release. The registries are the only interface between the FrugalEDA projects and the installer. On Linux arm64, LibrePCB is built from source, because no official version exists for this platform. Claude (Anthropic) assisted with the drawing.}
\label{fig:chain}
\end{figure}

The architecture has two layers (Fig.~\ref{fig:chain}).

\paragraph{Component layer} Each component has its own repository, version number and release cycle. When a tag \code{vX.Y.Z-release} is pushed, the pipeline of each of the three applications builds seven platform packages and publishes them, with their SHA-256 checksums, in the project's GitLab package registry. The simulators and the component library are published in the same way. Shared dependencies follow the same rule: JOINUS-D and L2SPICE do not compile the plotting library but download a pinned version of its binary development kit. The registries are the only interface between the FrugalEDA projects. In a release, all files come from CI jobs or official releases; none is added by hand.

\paragraph{Suite layer} The installer repository contains no application binaries. For each platform, one CI job runs four steps:
\begin{enumerate}
\item \emph{Load} the manifest \code{ci/components.yml}, the single source of truth for component versions and locations (Listing~\ref{lst:manifest}).
\item \emph{Stage} the payload: download each component, verify its checksum, extract it, and normalise its layout to one folder per component, whatever the structure of the original archive.
\item \emph{Render} the metadata: templates receive the resolved versions, and the job stops if a placeholder remains unresolved. The versions shown to the user are therefore those of the files actually packaged.
\item \emph{Build} the installer, then upload it with its checksum and bill of materials.
\end{enumerate}
A final job checks that the seven installers are present in the registry and only then creates the public release. An incomplete release cannot be published.

\begin{lstlisting}[float=!t,caption={Extract of the manifest \code{ci/components.yml}. Any value can be overridden by an environment or pipeline variable.},label={lst:manifest}]
LIBREPCB_VERSION:   "2.1.1"
SUPERLIBRE_VERSION: "v0.3"
JOINUSD_VERSION:    "v3.1.2"
L2SPICE_VERSION:    "v0.9.2"
FRUGALPLOT_VERSION: "v1.2.2"
JSIM_VERSION:       "v2.1"
JOSIM_VERSION:      "v2.7"
\end{lstlisting}

\paragraph{Two installers, one description} On macOS, Windows and Linux x64, the payload is packaged with the Qt Installer Framework~\cite{qtifw} as a graphical wizard. This framework is not distributed for Linux arm64. On this platform, the same payload is packaged as a self-extracting archive~\cite{makeself} with a terminal installer. The component list, dependencies, display order and licences of the terminal installer are extracted from the metadata of the graphical one. This information is therefore written only once.

\paragraph{Hosted and local runners} Each platform has its own configuration file, in which a label selects the machine, or runner, that executes the job. Runners hosted by GitLab and local machines can therefore be combined. For version 1.0.0, the macOS x64 versions of the applications and simulators were built on a local Intel-based Mac registered as a GitLab runner. A team without a suitable machine can deactivate a platform with two small edits (Listing~\ref{lst:deactivate}).

\begin{lstlisting}[float=!t,caption={Deactivating a platform, here macOS x64, in the file \code{.gitlab-ci.yml} of an application (extract). The same two edits apply to the installer, where the list of platforms is in \code{ci/components.yml}.},label={lst:deactivate}]
include:
  - local: 'ci/variables.yml'
  - local: 'ci/platforms/macos-arm64.yml'
# - local: 'ci/platforms/macos-x64.yml'    # 1. commented out
  - local: 'ci/platforms/ubuntu2404-x64.yml'
  # ... four other platforms

variables:                                 # 2. macos-x64 removed
  PLATFORMS_ALL: "macos-arm64 ubuntu2404-x64 ubuntu2404-arm64
                  centos9-x64 centos9-arm64 windows-x64"
\end{lstlisting}

\paragraph{Closing upstream gaps} LibrePCB publishes binaries for five of the seven targets, the two Linux x64 systems sharing one archive, but not for Linux arm64. For this platform, a dedicated CI pipeline builds LibrePCB from source, on CentOS Stream 9 so that the result also runs on Ubuntu 24.04, and checks it on both systems. The result is stored in a mirror of LibrePCB in the installer's package registry, together with copies of the official binaries. In version 1.0.0, the two Linux arm64 installers use this mirror, and the five others download the official binaries from the LibrePCB site. This build, which took 71~minutes for LibrePCB 2.1.1, is run separately, only when a new LibrePCB version is adopted.

\subsection{Software functionalities}
\label{sec:functionalities}

\paragraph{For users} The installer offers a selection of components with automatic dependencies: selecting JOINUS-D or L2SPICE also selects the simulators. The licence of each selected component is displayed for acceptance. The installer then configures the suite, which a set of separate downloads cannot do:
\begin{itemize}
\item It detects the user's LibrePCB workspace, or creates one, and places the component library in it. Three cases are handled: an existing workspace, a configuration whose workspace is missing, and no configuration.
\item It writes a small per-user file, \code{FrugalEDA.ini}, containing the installation folder and the locations and versions of the simulators. L2SPICE finds the simulators through this file, without any manual setting; JOINUS-D v3.1.2 contains its own copy of the same versions.
\item It adds menu entries, example circuits and a getting-started guide.
\item On removal, it deletes the applications but keeps the user's workspaces.
\end{itemize}
The installers are not yet signed, so macOS and Windows display a warning at first launch; the manual explains how to proceed. To update the suite, the previous version is removed first. The Linux arm64 installer also supports unattended installation, useful for classrooms and virtual machines. It checks the system libraries required by the applications, and names the distribution packages that provide the missing ones.

\paragraph{For maintainers} One type of tag builds and publishes the complete release; another builds a single platform for testing. The tag must match the version declared in the repository. The scripts are the same in CI and on a developer's computer, where one command builds the installer. Component versions can be replaced for a test, or a component taken from a local build, without editing any file (Section~\ref{sec:examples}).

\paragraph{Verification} Each Linux arm64 installer is tested on its target distribution before upload. The test performs an unattended installation in an empty home directory, a second installation over the first, and a removal, with 48 checks in total. These cover the installed files, configuration keys, simulator executables, menu entries and preservation of the user's workspace. LibrePCB is also started on a virtual display to confirm that it loads its bundled libraries. The macOS, Windows and Linux x64 installers were tested manually, those for Linux x64 in virtual machines running Ubuntu 24.04 and CentOS Stream 9.

\section{Illustrative examples}
\label{sec:examples}

\subsection{Releasing the complete suite}

To publish version 1.0.0, the maintainer updated the manifest and pushed one tag. Table~\ref{tab:release} gives the duration of each job, as recorded by GitLab, and the size of each installer. All jobs of this pipeline ran on runners hosted by GitLab, the macOS x64 applications and simulators having been built beforehand on a local runner (Section~\ref{sec:architecture}). The seven build jobs ran in parallel, and the successful run of the complete pipeline finished in 1159~s (19~min) for a cumulated job time of 51~min. The Windows job is the longest, at about 18~min. Because the components are already built, the duration depends on downloading and packaging, not on compilation.

\begin{table}[!t]
\caption{Release pipeline of FrugalEDA v1.0.0 (11 October 2026, successful run). Sizes in units of $10^6$ bytes. QtIFW: Qt Installer Framework.}
\label{tab:release}
\footnotesize
\centering
\begin{tabular}{@{}llrr@{}}
\toprule
Platform & Installer type & Job time (s) & Size (MB) \\
\midrule
macOS arm64 & QtIFW, graphical & 271 & 138 \\
macOS x64 & QtIFW, graphical & 404 & 155 \\
Windows x64 & QtIFW, graphical & 1074 & 160 \\
Ubuntu 24.04 x64 & QtIFW, graphical & 385 & 186 \\
CentOS Stream 9 x64 & QtIFW, graphical & 402 & 198 \\
Ubuntu 24.04 arm64 & makeself, terminal (tested in job) & 205 & 206 \\
CentOS Stream 9 arm64 & makeself, terminal (tested in job) & 221 & 218 \\
Release job & -- & 85 & -- \\
\midrule
\multicolumn{2}{@{}l}{Complete pipeline, elapsed time} & 1159 & -- \\
\bottomrule
\end{tabular}
\end{table}

\subsection{Reporting and recovering a tool chain}

Each installer is published with its bill of materials (Listing~\ref{lst:bom}), which lists the version, archive name and SHA-256 checksum of every downloaded component. A researcher can thus write ``simulations were performed with FrugalEDA v1.0.0'', and a reader can retrieve the versions of the schematic editor, library, converters and simulators involved, or simply install them all from the same file. The installers of version 1.0.0 are archived with a digital object identifier (DOI)~\cite{zenodo}, so that they remain available independently of the development platform.

\begin{lstlisting}[float=!t,basicstyle=\ttfamily\scriptsize,columns=fixed,basewidth=0.5em,caption={Extract of the bill of materials published for Ubuntu 24.04 arm64 (checksums shortened here).},label={lst:bom}]
librepcb         2.1.1  librepcb-2.1.1-linux-aarch64.tar.gz       499fd8cb...
superlibre       v0.3   superlibre-v0.3.zip                       d2f68fe1...
joinusd          v3.1.2 joinus-d-v3.1.2-ubuntu2404-arm64.tar.gz   4b37b39c...
l2spice          v0.9.2 l2spice-v0.9.2-ubuntu2404-arm64.tar.gz    8e0dbe2a...
frugalplot       v1.2.2 frugalplot-v1.2.2-ubuntu2404-arm64.tar.gz d41615a5...
simulators/JSIM  v2.1   jsim-v2.1-ubuntu2404-arm64.tar.gz         19118f14...
simulators/JoSIM v2.7   josim-v2.7-ubuntu2404-arm64.tar.gz        82f1b02f...
\end{lstlisting}

The two example circuits supplied with the suite were simulated with the installed applications on all seven platforms. A visual comparison of the simulated curves showed no difference between platforms.

\subsection{Building variants of the suite}

The commands of Listing~\ref{lst:local} build an installer on the developer's machine. They show how to select another published version of one component, include a local build that is not yet released, or leave a component out.

\begin{lstlisting}[float=!t,language=bash,caption={Local builds with the scripts used in CI.},label={lst:local}]
./build-installer.sh                                    # pinned versions
L2SPICE_VERSION=vX.Y.Z ./build-installer.sh             # another version
JOINUSD_LOCAL=/path/to/JOINUS-D.app ./build-installer.sh  # local build
./build-installer.sh --exclude joinusd                  # reduced suite
\end{lstlisting}

\subsection{Installing the suite}

Graphical installation follows the usual wizard steps. The user selects the components, whose versions are those of the manifest (Fig.~\ref{fig:wizard}a). Once the files are installed, the wizard reports how the LibrePCB workspace was configured: in the case shown, no workspace existed, so one was created and the component library was placed in it (Fig.~\ref{fig:wizard}b). On Linux arm64, an unattended installation takes one command:
\begin{lstlisting}[language=bash]
./frugaleda-installer-v1.0.0-ubuntu2404-arm64.run \
    -- --yes --accept-licenses
\end{lstlisting}

\begin{figure}[!t]
\centering
\includegraphics[width=0.85\textwidth]{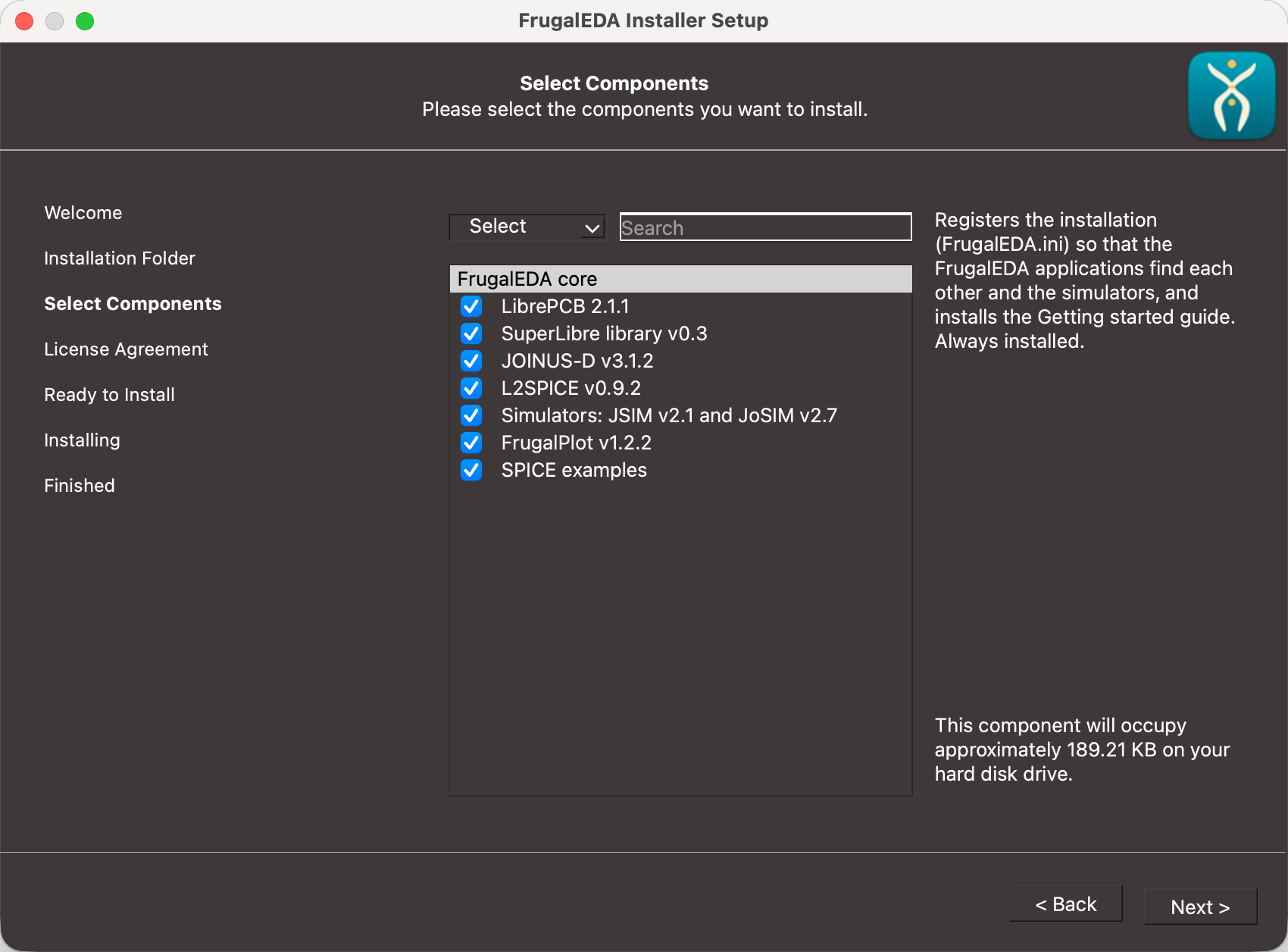}\\[2pt]
(a)\\[6pt]
\includegraphics[width=0.85\textwidth]{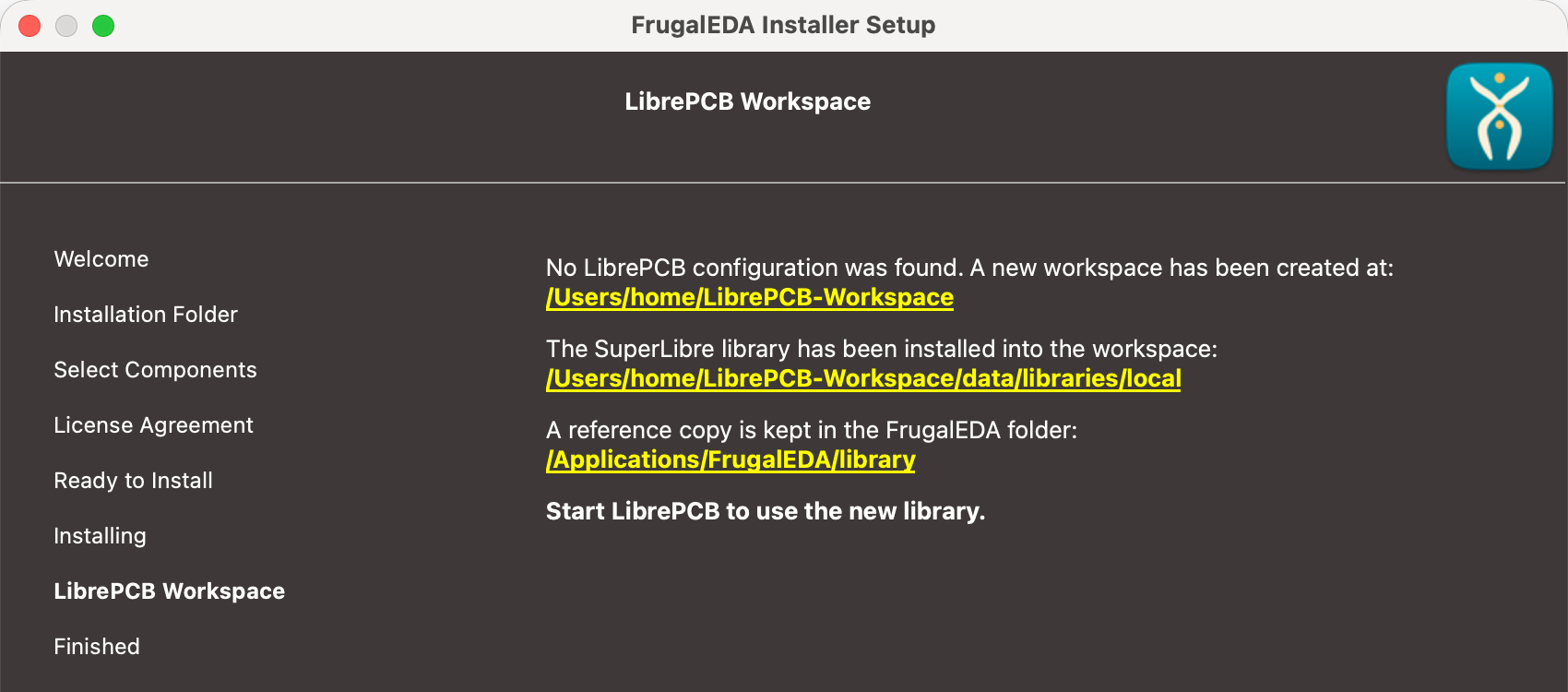}\\[2pt]
(b)
\caption{Graphical installer of FrugalEDA v1.0.0 on macOS: (a)~selection of the components, with their versions; (b)~report on the LibrePCB workspace after installation (lower part of the window cropped).}
\label{fig:wizard}
\end{figure}

\section{Impact}
\label{sec:impact}

\paragraph{More time for design} Designing superconducting circuits is demanding: a 2018 review noted that reasonable chances of success require highly trained personnel, typically with a doctoral degree~\cite{fourie2018}. Time spent finding, installing and connecting tools adds to this difficulty without advancing the design. FrugalEDA-installer removes this step. One file replaces seven separate downloads, places the component library in the LibrePCB workspace and tells L2SPICE where to find the simulators. On an Intel-based Mac, the installation took less than two minutes, and a first simulated curve was obtained in JOINUS-D within the next two minutes, with the built-in example of a single-flux-quantum (SFQ) pulse generator. Users start with a complete flow, from schematic to simulation, margin and yield analysis, and can concentrate on their circuits. Because the same suite is available on seven platforms, it also suits courses and teams whose members use different computers.

\begin{figure}[!t]
\centering
\includegraphics[width=0.85\textwidth]{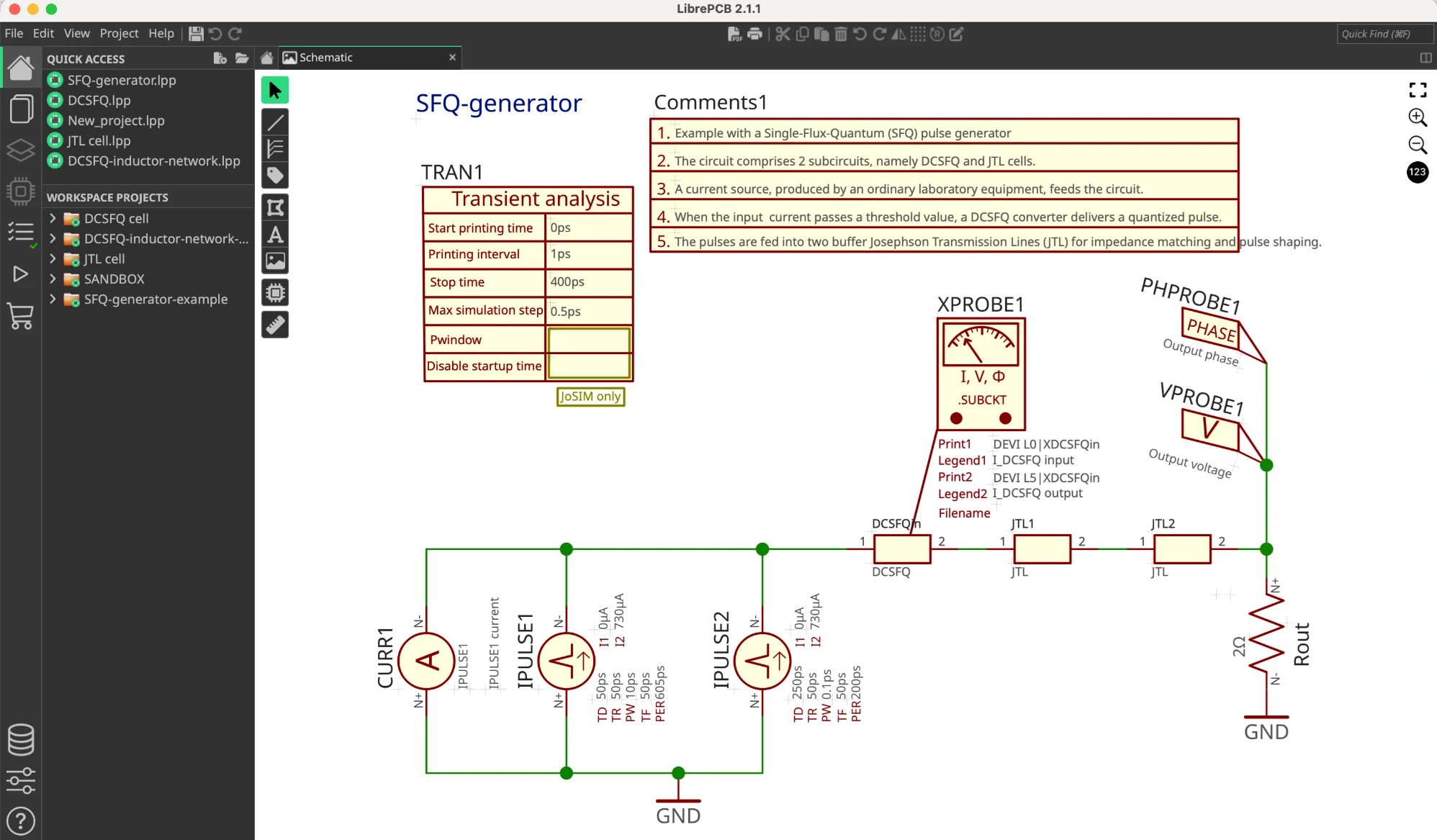}\\[2pt]
(a)\\[6pt]
\includegraphics[width=0.85\textwidth]{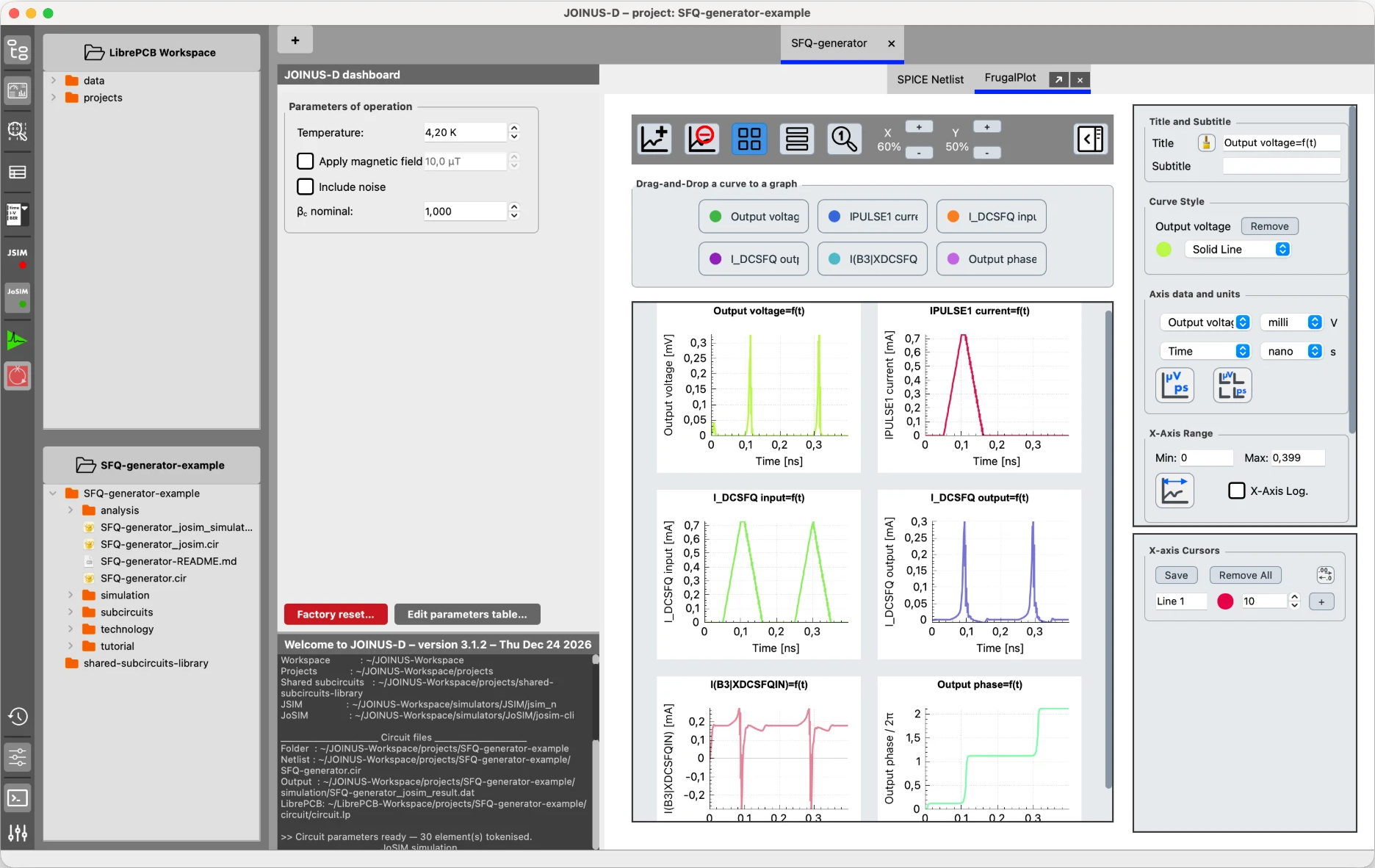}\\[2pt]
(b)
\caption{Built-in example of an SFQ pulse generator, on macOS: (a)~schematic in LibrePCB; (b)~simulation with JoSIM in JOINUS-D. Each of the two input current pulses produces one SFQ pulse in the output voltage and increases the output phase by $2\pi$.}
\label{fig:example}
\end{figure}

\paragraph{Education and outreach} Education and outreach are a central purpose of FrugalEDA. The suite aims to make superconducting electronics accessible earlier in the curriculum and to a wider audience, beyond specialised research groups. Example circuits with illustrated tutorials are supplied with the suite and can be opened directly from JOINUS-D and L2SPICE (Fig.~\ref{fig:example}). Together with a getting-started guide, they allow a newcomer to run a first simulation without drawing a circuit or configuring any tool. As the suite is free and runs offline on ordinary computers, students can also use it at home.

\paragraph{A suite that can grow} The surveys cited in Section~\ref{sec:motivation} identify further tools needed for larger circuits, including timing analysis, logic synthesis and automated layout~\cite{gajtools,fourie2018}. The installer provides a framework for adding such modules step by step: a layout editor, design-rule and layout-versus-schematic checks, timing analysis, or logic simulation and synthesis from hardware description languages such as VHDL and Verilog. Free and open-source programs already exist for these last steps, for example GHDL~\cite{ghdl} for VHDL simulation and Yosys~\cite{yosys} for logic synthesis, from Verilog or, through GHDL, from VHDL. Packaging a new module requires a manifest entry, a folder of metadata and licences, and short additions to the scripts. The main effort lies in making the tools work together through compatible file formats, such as SPICE for circuit netlists, GDSII for layouts, and VHDL or Verilog for logic descriptions.

\paragraph{Reuse for other suites} The packaging and release steps do not depend on superconducting electronics. Other teams can adapt them to build dedicated suites from their own programs, by replacing the component list, names, logo and application-specific configuration.

\paragraph{Comparable and traceable results} A common, versioned set of tools makes it easier to compare simulators on the same circuit, to study how results depend on the tools, and to repeat an analysis with the same versions.

\paragraph{Users} Free and open-source, the suite is intended for students, researchers and engineers. It extends JOINUS, a tool that can be used for studies of single-flux-quantum and adiabatic logic families~\cite{alljj,aqfpdelay}.

\section{Conclusions}
\label{sec:conclusions}

FrugalEDA-installer delivers a complete suite for the design of superconducting circuits as a single file, on seven platforms. Users obtain a configured flow, from schematic to simulation and analysis, and can concentrate on their circuits rather than on their tools. With its built-in examples and tutorials, the suite is also a means of education and outreach towards students and a wider audience.

For developers, one tag builds and publishes the whole suite in about 19~minutes, and each installer comes with the list of the exact versions it contains. This automated process allows the suite to grow: future work will aim to add modules such as a layout editor, design checks, timing analysis and logic synthesis, with compatible file formats between tools. The same approach can be reused to build other suites. The installers themselves will be improved with signatures, wider automatic tests and online updates.

\section*{CRediT authorship contribution statement}
\textbf{Pascal Febvre}: Conceptualization, Software, Validation, Writing -- original draft, Writing -- review \& editing, Funding acquisition, Project administration. \textbf{Arsenii Serebriakov}: Software. \textbf{Eric K. Herman}: Software, Writing -- review \& editing.

\section*{Declaration of competing interest}
The authors declare that they have no known competing financial interests or personal relationships that could have appeared to influence the work reported in this paper.

\section*{Declaration of generative AI and AI-assisted technologies in the manuscript preparation process}
The authors used Claude (Anthropic) to help develop the installer and its CI/CD scripts, to edit the text, and to assist with the drawing of Figs.~\ref{fig:flow} and~\ref{fig:chain}. They reviewed and edited all of it and take full responsibility for the published article.

\section*{Data availability}
The source code of FrugalEDA-installer v1.0.0, the seven installers, their checksums and their bills of materials are archived on Zenodo~\cite{zenodo} and available on GitHub (Tables~\ref{tab:code} and~\ref{tab:exe}). The archive contains the suite components as executables only; their source code is available at \url{https://gitlab.com/frugaleda} and, for LibrePCB, from its own project~\cite{librepcb}.

\section*{Acknowledgements}
This work was supported by SEFIRA and funded through the NGI0 Core Fund and the NGI0 Commons Fund, funds established by NLnet with financial support from the European Commission's Next Generation Internet programme, under the aegis of DG Communications Networks, Content and Technology under grant agreements No~101092990 and No~101135429. Additional funding is made available by the Swiss State Secretariat for Education, Research and Innovation (SERI). The authors thank Sasan Razmkhah for the co-development of JOINUS, and the developers of LibrePCB, JSIM, JoSIM, QCustomPlot, the Qt Installer Framework, makeself and linuxdeploy~\cite{linuxdeploy}.

\bibliographystyle{elsarticle-num}
\bibliography{references}

@inproceedings{spack, author={Gamblin, Todd and LeGendre, Matthew and Collette, Michael R. and Lee, Gregory L. and Moody, Adam and de Supinski, Bronis R. and Futral, Scott}, title={The {Spack} package manager: bringing order to {HPC} software chaos}, booktitle={Proc. Int. Conf. for High Performance Computing, Networking, Storage and Analysis (SC15)}, year={2015}, pages={1--12}, doi={10.1145/2807591.2807623}}

@inproceedings{easybuild, author={Hoste, Kenneth and Timmerman, Jens and Georges, Andy and De Weirdt, Stijn}, title={{EasyBuild}: building software with ease}, booktitle={2012 SC Companion: High Performance Computing, Networking Storage and Analysis}, year={2012}, pages={572--582}, doi={10.1109/SC.Companion.2012.81}}

@article{eessi, author={Dr{\"o}ge, Bob and Holanda Rusu, Victor and Hoste, Kenneth and van Leeuwen, Caspar and O'Cais, Alan and R{\"o}blitz, Thomas}, title={{EESSI}: a cross-platform ready-to-use optimised scientific software stack}, journal={Software: Practice and Experience}, volume={53}, number={1}, pages={176--210}, year={2023}, doi={10.1002/spe.3075}}

@article{materiapps, author={Motoyama, Yuichi and Yoshimi, Kazuyoshi and Kato, Takeo and Todo, Synge}, title={{MateriApps LIVE!} and {MateriApps Installer}: environment for starting and scaling up materials science simulations}, journal={SoftwareX}, volume={20}, pages={101210}, year={2022}, doi={10.1016/j.softx.2022.101210}}

@article{sideloader, author={Ionel, Andrei and B{\u{a}}utu, Elena}, title={Snap package {Sideloader}: a decentralized application store for snap-based software distribution}, journal={SoftwareX}, volume={35}, pages={102916}, year={2026}, doi={10.1016/j.softx.2026.102916}}

@article{neurodesk, author={Renton, Angela I. and Dao, Thuy T. and Johnstone, Tom and Civier, Oren and Sullivan, Ryan P. and White, David J. and others}, title={{Neurodesk}: an accessible, flexible and portable data analysis environment for reproducible neuroimaging}, journal={Nature Methods}, volume={21}, number={5}, pages={804--808}, year={2024}, doi={10.1038/s41592-023-02145-x}}

@article{bioconda, author={Gr{\"u}ning, Bj{\"o}rn and Dale, Ryan and Sj{\"o}din, Andreas and Chapman, Brad A. and Rowe, Jillian and Tomkins-Tinch, Christopher H. and Valieris, Renan and K{\"o}ster, Johannes and {The Bioconda Team}}, title={{Bioconda}: sustainable and comprehensive software distribution for the life sciences}, journal={Nature Methods}, volume={15}, number={7}, pages={475--476}, year={2018}, doi={10.1038/s41592-018-0046-7}}

@article{fair4rs, author={Barker, Michelle and Chue Hong, Neil P. and Katz, Daniel S. and Lamprecht, Anna-Lena and Martinez-Ortiz, Carlos and Psomopoulos, Fotis and Harrow, Jennifer and Castro, Leyla Jael and Gruenpeter, Morane and Martinez, Paula Andrea and Honeyman, Tom}, title={Introducing the {FAIR} Principles for research software}, journal={Scientific Data}, volume={9}, pages={622}, year={2022}, doi={10.1038/s41597-022-01710-x}}

@article{joinus, author={Razmkhah, Sasan and Febvre, Pascal}, title={{JOINUS}: a user-friendly open-source software to simulate digital superconductor circuits}, journal={IEEE Transactions on Applied Superconductivity}, volume={30}, number={5}, pages={1--7}, year={2020}, doi={10.1109/TASC.2020.2976600}}

@article{josim, author={Delport, Johannes A. and Jackman, Kyle and le Roux, Paul and Fourie, Coenrad J.}, title={{JoSIM}---superconductor {SPICE} simulator}, journal={IEEE Transactions on Applied Superconductivity}, volume={29}, number={5}, pages={1--5}, year={2019}, doi={10.1109/TASC.2019.2897312}}

@article{coldflux, author={Fourie, Coenrad J. and Jackman, Kyle and Delport, Johannes A. and Schindler, Lieze and Hall, Tessa and Febvre, Pascal and others}, title={Results from the {ColdFlux} superconductor integrated circuit design tool project}, journal={IEEE Transactions on Applied Superconductivity}, volume={33}, number={8}, pages={1--26}, year={2023}, doi={10.1109/TASC.2023.3306381}}

@article{docker, author={Boettiger, Carl}, title={An introduction to {Docker} for reproducible research}, journal={ACM SIGOPS Operating Systems Review}, volume={49}, number={1}, pages={71--79}, year={2015}, doi={10.1145/2723872.2723882}}

@article{robust, author={Taschuk, Morgan and Wilson, Greg}, title={Ten simple rules for making research software more robust}, journal={PLOS Computational Biology}, volume={13}, number={4}, pages={e1005412}, year={2017}, doi={10.1371/journal.pcbi.1005412}}

@inproceedings{jsim, author={Fang, Emerson S. and Van Duzer, Theodore}, title={A {Josephson} integrated circuit simulator ({JSIM}) for superconductive electronics application}, booktitle={Extended Abstracts of the International Superconductivity Electronics Conference (ISEC)}, address={Tokyo, Japan}, pages={407--410}, year={1989}}

@misc{librepcb, author={{LibrePCB developers}}, title={{LibrePCB}: free {EDA} software to develop printed circuit boards}, howpublished={\url{https://librepcb.org}}, note={Accessed 23 December 2026}}

@misc{qtifw, author={{The Qt Company}}, title={{Qt Installer Framework} manual}, howpublished={\url{https://doc.qt.io/qtinstallerframework/}}, note={Accessed 23 December 2026}}

@misc{makeself, author={{makeself developers}}, title={makeself: self-extracting archives for {Unix}}, howpublished={\url{https://makeself.io}}, note={Accessed 23 December 2026}}

@misc{qcustomplot, author={Eichhammer, Emanuel}, title={{QCustomPlot}: {Qt C++} widget for plotting and data visualization}, howpublished={\url{https://www.qcustomplot.com}}, note={Accessed 23 December 2026}}

@misc{linuxdeploy, author={{linuxdeploy developers}}, title={linuxdeploy: {AppDir} creation and maintenance tool}, howpublished={\url{https://github.com/linuxdeploy/linuxdeploy}}, note={Accessed 23 December 2026}}

@misc{zenodo, author={Febvre, Pascal and Serebriakov, Arsenii and Herman, Eric K.}, title={{FrugalEDA} installer: offline cross-platform installers for the {FrugalEDA} superconducting circuit design suite}, howpublished={Zenodo}, note={Version v1.0.0 [computer software]}, year={2026}, doi={10.5281/zenodo.25545064}}

@inproceedings{openlane, author={Shalan, Mohamed and Edwards, Tim}, title={Building {OpenLANE}: a 130 nm {OpenROAD}-based tapeout-proven flow}, booktitle={Proc. 39th Int. Conf. on Computer-Aided Design (ICCAD)}, year={2020}, pages={1--6}, doi={10.1145/3400302.3415735}}

@article{realsilicon, author={Edwards, R. Timothy and Shalan, Mohamed and Kassem, Mohamed}, title={Real silicon using open-source {EDA}}, journal={IEEE Design \& Test}, volume={38}, number={2}, pages={38--44}, year={2021}, doi={10.1109/MDAT.2021.3050000}}

@article{bestpractices, author={Wilson, Greg and Aruliah, D. A. and Brown, C. Titus and Chue Hong, Neil P. and Davis, Matt and Guy, Richard T. and Haddock, Steven H. D. and Huff, Kathryn D. and Mitchell, Ian M. and Plumbley, Mark D. and Waugh, Ben and White, Ethan P. and Wilson, Paul}, title={Best practices for scientific computing}, journal={PLoS Biology}, volume={12}, number={1}, pages={e1001745}, year={2014}, doi={10.1371/journal.pbio.1001745}}

@article{wrspice, author={Whiteley, Stephen R.}, title={{Josephson} junctions in {SPICE3}}, journal={IEEE Transactions on Magnetics}, volume={27}, number={2}, pages={2902--2905}, year={1991}, doi={10.1109/20.133816}}

@article{pscan, author={Polonsky, S. V. and Semenov, V. K. and Shevchenko, P. N.}, title={{PSCAN}: personal superconductor circuit analyser}, journal={Superconductor Science and Technology}, volume={4}, number={11}, pages={667--670}, year={1991}, doi={10.1088/0953-2048/4/11/031}}

@inproceedings{lmeter, author={Bunyk, P. and Rylov, S.}, title={Automated calculation of mutual inductance matrices of multilayer superconductor integrated circuits}, booktitle={Extended Abstracts of the 4th International Superconductive Electronics Conference (ISEC)}, address={Boulder, CO, USA}, pages={62}, year={1993}}

@misc{ghdl, author={{GHDL developers}}, title={{GHDL}: open-source analyser, compiler, simulator and synthesiser for {VHDL}}, howpublished={\url{https://github.com/ghdl/ghdl}}, note={Accessed 23 December 2026}}

@misc{yosys, author={{YosysHQ}}, title={{Yosys} Open Synthesis Suite}, howpublished={\url{https://github.com/YosysHQ/yosys}}, note={Accessed 23 December 2026}}

@misc{klayout, author={{KLayout developers}}, title={{KLayout}: layout viewer and editor}, howpublished={\url{https://www.klayout.de}}, note={Accessed 23 December 2026}}

@misc{cadence, author={{Cadence Design Systems}}, title={Electronic design automation software}, howpublished={\url{https://www.cadence.com}}, note={Accessed 23 December 2026}}

@misc{sonnet, author={{Sonnet Software}}, title={{Sonnet Suites}: electromagnetic simulation software}, howpublished={\url{https://www.sonnetsoftware.com}}, note={Accessed 23 December 2026}}

@misc{constructor, author={{conda community}}, title={constructor: tool for creating installers from conda packages}, howpublished={\url{https://github.com/conda/constructor}}, note={Accessed 23 December 2026}}

@article{fourie2018, author={Fourie, Coenrad J.}, title={Digital superconducting electronics design tools---status and roadmap}, journal={IEEE Transactions on Applied Superconductivity}, volume={28}, number={5}, pages={1--12}, year={2018}, doi={10.1109/TASC.2018.2797253}}

@article{aqfpdelay, author={Yamae, Taiki and Takeuchi, Naoki and Yoshikawa, Nobuyuki}, title={Adiabatic quantum-flux-parametron with delay-line clocking: logic gate demonstration and phase skipping operation}, journal={Superconductor Science and Technology}, volume={34}, number={12}, pages={125002}, year={2021}, doi={10.1088/1361-6668/ac2e9f}}

@article{alljj, author={Cong, Haolin and Razmkhah, Sasan and Karamuftuoglu, Mustafa Altay and Pedram, Massoud}, title={Superconductor logic implementation with all-{JJ} inductor-free cell library}, journal={IEEE Transactions on Applied Superconductivity}, volume={34}, number={9}, pages={1--10}, year={2024}, doi={10.1109/TASC.2024.3430975}}

@article{gajtools, author={Gaj, Kris and Herr, Quentin P. and Adler, Victor and Krasniewski, Andy and Friedman, Eby G. and Feldman, Marc J.}, title={Tools for the computer-aided design of multigigahertz superconducting digital circuits}, journal={IEEE Transactions on Applied Superconductivity}, volume={9}, number={1}, pages={18--38}, year={1999}, doi={10.1109/77.763251}}

@article{gajmethod, author={Gaj, Kris and Herr, Quentin P. and Adler, Victor and Brock, Darren K. and Friedman, Eby G. and Feldman, Marc J.}, title={Toward a systematic design methodology for large multigigahertz rapid single flux quantum circuits}, journal={IEEE Transactions on Applied Superconductivity}, volume={9}, number={3}, pages={4591--4606}, year={1999}, doi={10.1109/77.791915}}

@article{quirke, author={Haghparast, Majid and Heikkinen, Ronja and Ovaskainen, Samuel and Fuchs, Julian and Jokinen, Jussi P.P. and Mikkonen, Tommi}, title={{Quirk-E} quantum circuit simulator: integrated tool for quantum algorithm development}, journal={SoftwareX}, volume={32}, pages={102383}, year={2025}, doi={10.1016/j.softx.2025.102383}}

@article{dockerdeploy, author={Bermejo, Guillermo and Mac{\'i}as, {\'A}ngel and Herrera, Juan Luis and Laso, Sergio and Berrocal, Javier}, title={Automating {Docker} image deployment across network-segmented environments}, journal={SoftwareX}, volume={32}, pages={102414}, year={2025}, doi={10.1016/j.softx.2025.102414}}

@article{fath2024, author={Fath, Patrick and Moser, Manuel and Zachl, Georg and Pretl, Harald}, title={Open-source design of integrated circuits}, journal={e+i Elektrotechnik und Informationstechnik}, volume={141}, number={1}, pages={76--87}, year={2024}, doi={10.1007/s00502-023-01195-5}}

@inproceedings{openroad, author={Ajayi, Tutu and Chhabria, Vidya A. and Foga{\c{c}}a, Mateus and Hashemi, Soheil and Hosny, Abdelrahman and Kahng, Andrew B. and Kim, Minsoo and Lee, Jeongsup and Mallappa, Uday and Neseem, Marina and others}, title={Toward an open-source digital flow: first learnings from the {OpenROAD} project}, booktitle={Proc. 56th Annual Design Automation Conference (DAC)}, year={2019}, pages={1--4}, doi={10.1145/3316781.3326334}}

@article{ihppdk, author={Herman, Krzysztof and Herfurth, Norbert and Henkes, Tim and Andreev, Sergei and Scholz, Rene and M{\"u}ller, Markus and Krattenmacher, Mario and Pretl, Harald and Grabinski, Wladyslaw}, title={On the versatility of the {IHP} {BiCMOS} open source and manufacturable {PDK}: a step towards the future where anybody can design and build a chip}, journal={IEEE Solid-State Circuits Magazine}, volume={16}, number={2}, pages={30--38}, year={2024}, doi={10.1109/MSSC.2024.3372907}}

@article{fourrec, author={Jim{\'e}nez, Rafael C. and Kuzak, Mateusz and Alhamdoosh, Monther and Barker, Michelle and Batut, B{\'e}r{\'e}nice and Borg, Mikael and Capella-Gutierrez, Salvador and Chue Hong, Neil and Cook, Martin and Corpas, Manuel and others}, title={Four simple recommendations to encourage best practices in research software}, journal={F1000Research}, volume={6}, pages={876}, year={2017}, doi={10.12688/f1000research.11407.1}}

\section*{Current executable software version}

\begin{table}[H]
\small
\begin{tabular}{|l|>{\raggedright\arraybackslash}p{5.3cm}|>{\raggedright\arraybackslash}p{6.4cm}|}
\hline
\textbf{Nr.} & \textbf{Executable software metadata description} & \textbf{Metadata} \\
\hline
S1 & Current software version & v1.0.0 \\
\hline
S2 & Permanent link to executables of this version & \href{https://github.com/frugaleda/frugaleda-installer/releases/tag/v1.0.0-release}{\texttt{https://github.com/frugaleda/}\newline \texttt{frugaleda-installer/releases/}\newline \texttt{tag/v1.0.0-release}} \\
\hline
S3 & Legal Software License & Installer: Apache License 2.0. Each installed component keeps its own licence, shown during installation \\
\hline
S4 & Computing platforms/Operating Systems & macOS (arm64, x64), Windows (x64), Ubuntu 24.04 (x64, arm64), CentOS Stream 9 (x64, arm64) \\
\hline
S5 & Installation requirements \& dependencies & None on a desktop system; minimal Linux systems need the graphics libraries listed in the manual \\
\hline
S6 & Link to user manual & \url{https://frugaleda.gitlab.io} \\
\hline
S7 & Support email for questions & \href{mailto:frugaleda@sfq.fr}{frugaleda@sfq.fr} \\
\hline
\end{tabular}
\caption{Executable software metadata}
\label{tab:exe}
\end{table}

\end{document}